\documentclass[twocolumn]{article}
\usepackage[utf8]{inputenc}
\usepackage{cuted}
\usepackage{fancyhdr}
\usepackage{titling}
\usepackage{authblk}
\usepackage{caption}
\fancyheadoffset[L,R]{0pt}
\renewcommand{\headrulewidth}{0pt}

\fancypagestyle{plain}{\pagestyle{fancy}}

\usepackage{graphicx,psfrag,amsmath,times}
\usepackage{authblk}
\usepackage[numbers,compress]{natbib}
 \usepackage[
left=1.8cm,
right=1.8cm,
top=1.6cm,
bottom=1.6cm,
headheight=15pt,
headsep=0.4cm,
footskip=0.7cm
]{geometry}
\title{\textbf{Wide-Field Quantum Imaging with Undetected Photons for Macroscopic Binary Objects }}

\author[1*]{Gaytri Arya}
\author[1]{Paolo Bianchini}
\author[1]{Marco Scotto}
\author[1,2]{Alberto Diaspro}

\affil[1]{Nanoscopy, Istituto Italiano di Tecnologia, Genoa, Italy}
\affil[2]{DIFILAB Department of Physics, University of Genoa, Genoa, Italy}

\affil[ ]{\vspace{-1em}\textit{$^{*}$gaytriarya361@gmail.com}}
\date{}

\begin{document}
\maketitle

\begingroup
\renewcommand{\thefootnote}{}
\footnotetext{An abstract of this work was presented as an oral talk at the 17th International Conference on Fiber Optics and Photonics (Photonics 2026), IIT Hyderabad, India, 9--13 December 2026.}
\endgroup

\begin{strip}
\vspace{-3em}
\centering

\begin{minipage}{0.8\textwidth}   
\textbf{\textit{Abstract:}}
\textit{We demonstrate wide-field quantum imaging with undetected photons using a single PPKTP crystal. Macroscopic binary objects with features extending beyond 10 mm were reconstructed, and a 0.6 mm line width was detected, with a contrast-to-noise ratio (CNR) exceeding 6 and acquisition times of 22--44 s.}
\end{minipage}
\vspace{2 em}
\end{strip}
\vspace{4 em}


Quantum imaging with undetected photons (QIUP) \cite{lemos2014quantum} transfers image information between two wavelengths: the object is probed by one photon of a correlated pair, while the image is formed from the interference of its partner, so the photons that interact with the object are never detected. The technique is based on induced coherence between two indistinguishable signal--idler pair-generation processes, where interference in the signal field arises only when the corresponding idler paths remain fully indistinguishable \cite{zou1991induced,lahiri2015theory}. This decouples the illumination and detection wavelengths, allowing, for example, infrared probing with detection by a silicon camera \cite{kviatkovsky2020microscopy} and biological samples to be examined at infrared wavelengths with visible-range detection \cite{buzas2020biological}. Since its introduction, QIUP has been extended to holographic amplitude and phase retrieval \cite{topfer2022quantum,topfer2025synthetic}, video-rate acquisition \cite{gilaberte2021video}, phase-quadrature imaging \cite{haase2023phase} and compact, practical systems \cite{pearce2023practical}, and its spatial resolution have been analysed theoretically \cite{viswanathan2021resolution}; for a recent overview see Ref.~\cite{advances2024}. A persistent practical challenge is the phase stability of the nonlinear interferometer, which has been addressed by active stabilisation, short phase-stepping acquisitions \cite{topfer2022quantum}, single-frame off-axis holography \cite{offaxis2024} and phase-noise-resistant schemes \cite{tarrant2026phase}.

In this work, we implement QIUP using a single-crystal scheme, avoiding the spectral discrepancies that arise between two independently phase-matched PPKTP crystals in the conventional two-crystal configuration. The wide-field configuration further enables fast data acquisition. Here we image macroscopic binary objects of up to about 25~mm extent without active phase stabilisation, using a min--max envelope reconstruction that does not require a known stable phase, and we quantify the image quality by the contrast-to-noise ratio. Our 2 mm PPKTP crystal generates signal photons at 800 nm (bandwidth 4 nm) and idler photons at 1588 nm (bandwidth 19 nm) when pumped by a 532 nm laser.

\begin{figure}[t]
\centering
\includegraphics[width=\columnwidth]{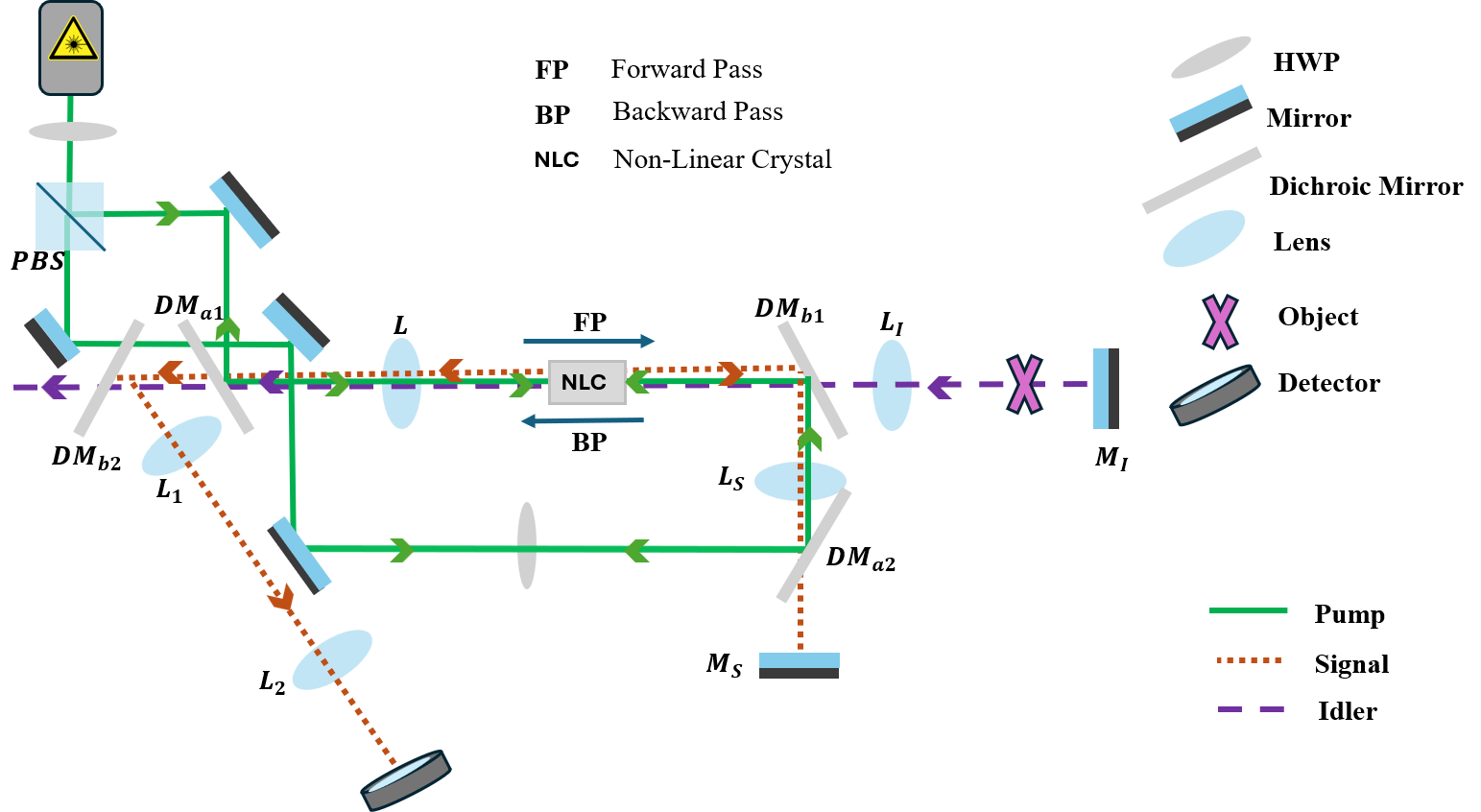}
\caption{QIUP setup schematic. Pump (532~nm, green), signal (800~nm, orange), and idler (1588~nm, purple) beams are indicated by color. All lenses have a 150~mm focal length except $L_{2}$ (75~mm); the signal field is imaged onto a detector (EMCCD).}
\label{fig1label}
\end{figure}

The experimental scheme is shown in Fig.~\ref{fig1label}. A vertically
polarized pump laser is split into two equal-power, orthogonally polarized components (H and V) using a half-wave plate (HWP) and a polarizing beam splitter (PBS). The vertically polarized beam is directed via a mirror and dichroic mirror ($DM_{a1}$) to a focusing
lens ($L$, 150~mm focal length) at the crystal. The dichroic mirrors, labeled $DM_{a}$ and $DM_{b}$, are distinguished by their spectral response: $DM_{a}$ reflects the pump while transmitting both signal
and idler fields, whereas $DM_{b}$ reflects the pump and signal fields while transmitting the idler. After separation at $DM_{b1}$, lenses $L_{I}$ and $L_{S}$ collimate the idler and signal fields, respectively. Placed one focal length from $L_{I}$ and $L_{S}$, mirrors $M_{I}$ and $M_{S}$ retro-reflect the idler (after interacting with the object) and signal fields,
respectively, remaining collimated upon return through the crystal, while the pump is diverted via $DM_{a2}$.

The horizontally polarized component from the PBS is rotated to vertical by a second HWP pass and focused onto the crystal after passing through $DM_{a2}$, generating a second signal--idler pair via
the backward pass (BP) of the pump. The idler and signal fields generated in the forward pass (FP) and BP subsequently travel along fully indistinguishable paths. Both fields are recollimated through lens $L$, with the crystal at its front focal plane; the signal field is separated at $DM_{b2}$ and directed to the detector, while the idler field is discarded. Lenses $L_{1}$ and $L_{2}$ form a telescope that relays the Fourier (far-field) plane of the crystal, located one focal length behind $L$, onto the EMCCD. Since the signal beam diameter (13~mm)
exceeds the detector's field of view ($\sim$8~mm), $L_{1}$ (150~mm) and $L_{2}$ (75~mm) are separated by 225~mm, giving 0.5$\times$ demagnification. Because the object, placed at $M_{I}$, lies in the Fourier plane of the crystal and the detector records the corresponding far-field plane of the signal, the reconstruction relies on momentum (far-field) correlations between the signal and idler fields \cite{fuenzalida2022resolution}.

\begin{figure}[t]
\centering
\includegraphics[width=\columnwidth]{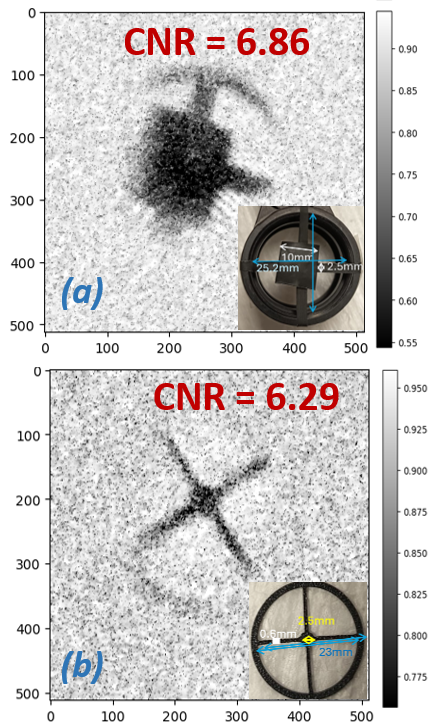}
\caption{ (a) Object~1: 10~mm black-foil square over a 25.2~mm cross pattern (2.5~mm linewidth); CNR~=~6.86. (b) Object~2: 0.6~mm-linewidth 3D-printed cross pattern; CNR~=~6.29. Insets show photographs of the corresponding objects. Colour scales are individually normalized per panel.}
\label{fig2label}
\end{figure}

The two reconstructed objects are shown in the insets of Fig.~\ref{fig2label}. Object~1 [Fig.~\ref{fig2label}(a)] is a black-foil square (10~mm side) over a cross pattern (2.5~mm linewidth, 25.2~mm extent),
comparable in size to the idler-arm optics used here. Object~2 [Fig.~\ref{fig2label}(b)] is a 3D-printed cross (23~mm arm span, 0.6~mm linewidth) with a central square feature (nominal 2.5~mm width); minor edge
irregularities from fabrication limits at this scale are independent of the optical reconstruction.

Data were acquired using an EMCCD (EM gain 200, 7.5~ms exposure, 3~MHz/14-bit readout), giving a kinetic cycle time of 0.111~s (9~Hz frame rate). For the first object, 200 frames were recorded (100 reference, 100 object), corresponding to a total acquisition time of 22.2~s. For the second object, 400 frames were recorded (200 reference, 200 object), corresponding to 44.4~s of acquisition.

Object transmission maps were reconstructed using a min--max envelope method without DC subtraction, estimating fringe visibility from the temporal intensity envelope across the frame ensemble. This approach was adopted since the interferometer was not actively
phase-locked, precluding conventional phase-stepping reconstruction in this collinear geometry, which requires a known stable phase.

Reconstruction quality was quantified via the contrast-to-noise ratio (CNR),
\begin{equation}
    \mathrm{CNR} = \frac{|\bar{I}_{\mathrm{obj}} - \bar{I}_{\mathrm{bg}}|}{\sigma_{\mathrm{bg}}},
    \label{eq:cnr}
\end{equation}
where $\bar{I}_{\mathrm{obj}}$ and  $\bar{I}_{\mathrm{bg}}$ are the mean transmission of the object and background, respectively, and $\sigma_{\mathrm{bg}}$ is the standard deviation of the background noise. The CNR was computed on the denoised transmission map, with object and background regions defined by Otsu thresholding.

Reconstructed images are shown in Fig.~\ref{fig2label}. Objects~1
and~2 yielded $\mathrm{CNR} = 6.86$ and $6.29$, respectively -- both clearly above the noise floor, spanning over an order of magnitude in feature size within a single configuration. For Object~1, the reconstruction [Fig.~\ref{fig2label}(a)] shows
partial edge degradation, likely arising from imperfect spatial overlap between the forward- and backward-pass idler beams across their full profile, rather than simple aperture clipping. The
larger idler beam size increases sensitivity to alignment-induced, spatially non-uniform indistinguishability. However, the CNR remained high (6.86). This effect is not apparent for Object~2 [Fig.~\ref{fig2label}(b)]. This identifies improved spatial overlap between the forward- and backward-pass idler beams
as a route to further improving reconstruction uniformity for larger objects.

In conclusion, we demonstrated wide-field QIUP imaging of macroscopic binary objects using a single crystal, with sub-minute acquisition (22--44 s). Objects spanning an order of magnitude in feature size
(10~mm to 0.6~mm) were imaged with CNR $>$ 6, clearly above the noise floor, with the 0.6~mm line detected. Edge degradation observed for the larger object, likely arising from imperfect spatial overlap between the forward- and backward-pass idler beams, suggests that larger
idler-arm optics and active phase stabilization would together improve reconstruction uniformity and enable conventional phase-resolved reconstruction methods in future work.

\fontsize{9pt}{10.5pt}\selectfont
\bibliographystyle{unsrtnat}
\bibliography{References}
\end{document}